\documentclass[aps,prl,reprint,groupedaddress]{revtex4-2}

\usepackage{amsmath,amssymb,bm,graphicx}
\usepackage{hyperref}

\begin{document}

\title{Spectral-Current Bounds on Dissipation in Stochastic Oscillations}

\author{Chunming Zheng}
\email{cmzheng@ynu.edu.cn}
\affiliation{School of Physics and Astronomy, Yunnan University, Kunming 650091, China}

\begin{abstract}
Stochastic oscillations occur in many biological systems, including biochemical clocks and neural circuits.
How much dissipation can we infer from an observed oscillation?
For stationary diffusions, we show that an oscillatory eigenfunction of the backward generator selects a trajectory current whose mean rate equals the spectral oscillation frequency.
The short-time fluctuations of this current give a lower bound on the entropy-production rate at arbitrary noise strength.
The same current inequality, applied to the stationary probability velocity, gives a complementary bound on the mean flow speed.
For weakly noisy limit cycles, the spectral-current fluctuation strength agrees to leading order with the spectral decay rate, recovering the dissipation--coherence relation studied by Santolin and Falasco [Phys. Rev. Lett. \textbf{135}, 057101 (2025)].
The mean flow speed approaches the orbit length divided by the period, so the speed bound reduces to the geometric limit of Nagayama and Ito [arXiv:2509.06421].
An isotropic Ornstein--Uhlenbeck focus saturates the spectral-current bound even in the absence of a deterministic limit cycle.
Using extended dynamic mode decomposition, we reconstruct the oscillatory eigenfunction from simulated Stuart--Landau trajectories.
On independent trajectories, the reconstructed mode yields finite-lag dissipation bounds close to those obtained with the model eigenfunction.
\end{abstract}

\maketitle


\textit{Introduction.—}
Stochastic oscillations are ubiquitous in biological and physical
systems, ranging from biochemical clocks to neuronal oscillations.
While nonequilibrium driving sustains autonomous oscillations,
fluctuations degrade their temporal coherence, limiting the number
of coherent cycles. The thermodynamic cost of temporal precision has been
extensively studied in stochastic thermodynamics,
particularly for biochemical clocks
~\cite{Gaspard2002,CaoTu2015,BaratoSeifert2016,Fei2018,Pearson2021}.

Thermodynamic uncertainty relations (TURs) and thermodynamic
speed limits (TSLs) establish fundamental constraints on the
precision and speed of stochastic dynamics in terms of dissipation
and dynamical activity
~\cite{BaratoSeifert2015,Gingrich2016,ShiraishiFunoSaito2018,VoVuHasegawa2020,VuSaito2023}.
For Markov jump processes, thermodynamic constraints on
oscillatory coherence have been investigated from spectral
and current-based perspectives
~\cite{BaratoSeifert2017,Marsland2019}, with a universal
dissipation--coherence trade-off (DCT) conjectured to relate
the number of coherent oscillations to the dissipation per
period~\cite{OberreiterSeifertBarato2022}.

In continuous stochastic systems, complementary approaches based
on spectral properties, current fluctuations, and correlation
asymmetry have revealed thermodynamic constraints on oscillatory
dynamics~\cite{RemleinWeissmannSeifert2022,Zheng2025,Shiraishi2023}.
For weakly noisy limit cycles, explicit dissipation--coherence
bounds have been derived
~\cite{SantolinFalasco2025,NagayamaIto2025,Kolchinsky2026},
and a geometric connection between the DCT and thermodynamic
speed limits has been established~\cite{NagayamaIto2025}.

The complex eigenvalues of the Markov generator provide
a spectral description of oscillatory coherence in terms of
oscillation frequencies and decay rates.
Thermodynamic constraints on these spectral properties have
been extensively investigated for Markov jump processes
~\cite{OhgaItoKolchinsky2023,UhlSeifert2019,XuKolchinskyDelvenneIto2025,Kolchinsky2024}.
However, spectral coherence alone does not guarantee a
strictly positive lower bound on dissipation per period
~\cite{Shiraishi2026}.
Thermodynamic constraints can also depend explicitly on
the properties of eigenmodes, rather than on eigenvalues alone
~\cite{Gu2026,KolchinskyOhgaIto2026}.

For continuous stochastic oscillators, the argument of the
slowest-decaying oscillatory eigenfunction of the backward
generator defines the stochastic asymptotic phase
~\cite{ThomasLindner2014,PerezCervera2023}.
Here we ask how the geometry of this eigenfunction encodes
the thermodynamic cost of stochastic oscillations beyond
the weak-noise regime.

In this Letter, we show that an oscillatory eigenfunction
selects a fluctuating trajectory current whose stationary
mean rate exactly equals the spectral frequency.
Using the symmetric--antisymmetric decomposition of the
backward generator~\cite{DaCostaPavliotis2023}, we establish
the exact finite-noise dissipation bound
\begin{equation}
 \sigma\geq\frac{\lambda_I^2}{V_Q},
 \label{eq:main}
\end{equation}
where $\sigma$ is the stationary entropy-production rate,
$\lambda_I$ is the spectral frequency, and $V_Q$ is the
short-time variance coefficient of the eigenmode-selected
current. The bound depends on both the amplitude and phase
of the eigenfunction through $V_Q$.

Applying the same current inequality to a trajectory
current weighted by the stationary probability velocity
yields a complementary bound on the mean flow speed.
Both bounds hold at arbitrary noise strength and recover
the established dissipation--coherence trade-off and
geometric thermodynamic speed limit, respectively, for
weakly noisy limit cycles
~\cite{SantolinFalasco2025,NagayamaIto2025,Kolchinsky2026}.
We illustrate their finite-noise behavior with a noisy
Stuart--Landau oscillator and show that the spectral-current
bound saturates in an isotropic Ornstein--Uhlenbeck focus
without a deterministic limit cycle.
We further demonstrate dissipation inference from
simulated Stuart--Landau trajectories.

\textit{Spectral current and dissipation bound.—}
Consider a stationary overdamped diffusion process governed
by the Langevin equation
\begin{equation}
  \dot{\bm{X}} = \bm{F}(\bm{X}) + \sqrt{2\epsilon} \, G \bm{\xi}(t),
  \label{eq:sde}
\end{equation}
where $\epsilon>0$ is the noise strength, $\bm F$ is the
deterministic drift, and the independent Gaussian white noises
satisfy $\langle\xi_i(t)\xi_j(t')\rangle
=\delta_{ij}\delta(t-t')$.
For simplicity, we restrict ourselves to a constant,
positive-definite diffusion tensor $D=GG^{\mathsf T}$.
For a stationary density $p$, the probability current
$\bm J=\bm Fp-\epsilon D\nabla p$ satisfies
$\nabla\cdot\bm J=0$.
Writing $\bm v=\bm J/p$ for the local probability velocity and
$\langle f\rangle_p=\int f(\bm x)p(\bm x)\,d\bm x$
for the stationary average, the entropy-production rate is
$\sigma=\epsilon^{-1}
\langle\bm v^{\mathsf T}D^{-1}\bm v\rangle_p$
~\cite{Seifert2012}.

The Kolmogorov backward generator acting on observables is
\begin{equation}
 L=\bm F\cdot\nabla
+\epsilon\nabla\cdot(D\nabla).
 \label{eq:generator}
\end{equation}
To relate its spectral properties to the stationary
probability flow, we use the standard symmetric--antisymmetric
decomposition~\cite{Graham1977,DaCostaPavliotis2023}
\begin{equation}
 L=L_s+L_a,\qquad
 L_s=\epsilon p^{-1}\nabla\!\cdot(pD\nabla),\qquad
 L_a=\bm v\!\cdot\nabla ,
 \label{eq:decomp}
\end{equation}
where $L_s^\dagger=L_s$ and $L_a^\dagger=-L_a$,
with $\dagger$ denoting the adjoint with respect to the
stationary inner product
$\langle f,g\rangle_p=\langle f^*g\rangle_p$.
The symmetric part describes reversible diffusive relaxation,
whereas the antisymmetric part advects observables along the
stationary probability flow.
Details of the decomposition and its relation to
forward Fokker--Planck decompositions~\cite{Qian2013}
are given in Sec.~\ref{sec:SMdecomp} of the
Supplemental Material~\cite{SM}.

\begin{figure}[t!]
    \centering
    \includegraphics[width=\linewidth]{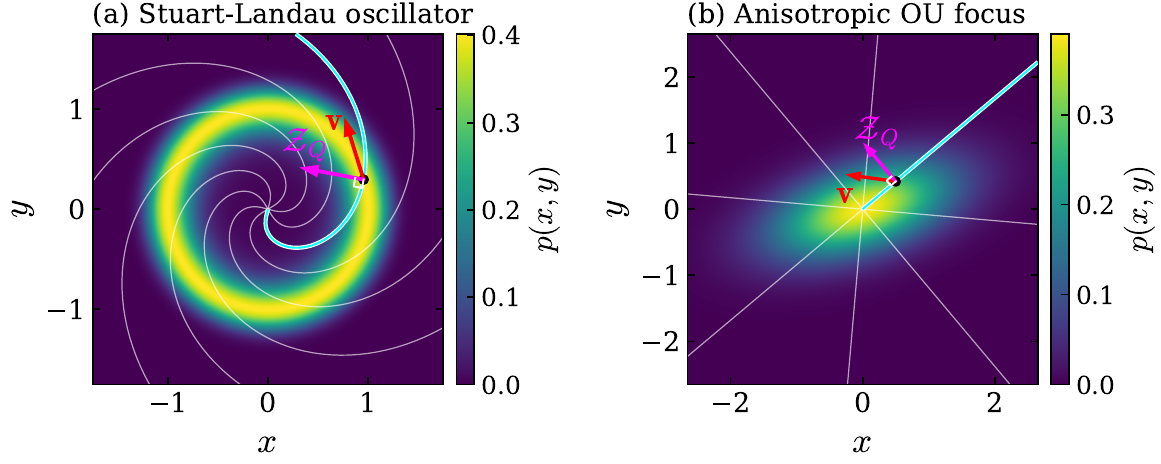}
    \caption{Local orientations of the stationary probability
    velocity $\bm v$ (red arrows) and the spectral covector
    $\bm{\mathcal Z}_Q$ (magenta arrows) for
    (a) the noisy Stuart--Landau oscillator with
    $\mu=1$, $\omega=5$, $c=2$, and $\epsilon=0.05$,
    and (b) the anisotropic Ornstein--Uhlenbeck focus with
    $\gamma=1$, $\omega=0.7$, $\alpha=0.1$, and
    $\epsilon=1$, where $A=-\gamma I+\omega J$ and
    $D=\operatorname{diag}(1,\alpha)$.
    The background color represents the stationary probability
    density, while the white curves denote eigenphase isochrons
    (level sets of $\phi=\arg Q$).
    In each panel, the highlighted isochron passes through
    a representative point (black dot), where the two fields
    are evaluated. Arrows indicate local directions.}
    \label{fig:geometry}
\end{figure}

Let $Q$ denote the dominant oscillatory eigenmode of the
backward generator,
\begin{equation}
 LQ=(-\lambda_R+i\lambda_I)Q,\qquad Q=Re^{i\phi},
 \label{eq:eig}
\end{equation}
where $R=|Q|$ and $\phi=\arg Q$ are the eigenmode amplitude
and stochastic asymptotic phase, respectively, while
$\lambda_R>0$ and $\lambda_I\neq0$ denote the spectral decay
rate and signed angular frequency.
As the slowest-decaying oscillatory eigenmode, $Q$ governs
long-time oscillatory relaxation, with $\lambda_R^{-1}$
setting the characteristic coherence time.
We define $M=\langle R^2\rangle_p$.

Since $L_s$ is self-adjoint and $L_a$ is anti-self-adjoint,
their contributions to $\langle Q,LQ\rangle_p$ are real
and purely imaginary, respectively.
Taking the imaginary part and the negative real part of
$\langle Q,LQ\rangle_p/M$ gives
\begin{equation}
 \lambda_I=\frac{1}{M}\left\langle
 R^2\bm v\cdot\nabla\phi
 \right\rangle_p ,
 \label{eq:lambdaI}
\end{equation}
and
\begin{equation}
 \lambda_R=\frac{\epsilon}{M}\left\langle
 (\nabla R)^{\mathsf T}D\nabla R+
 R^2(\nabla\phi)^{\mathsf T}D\nabla\phi
 \right\rangle_p .
 \label{eq:lambdaR}
\end{equation}
For a given eigenmode, the oscillation frequency thus
arises from irreversible probability transport, whereas
the decay rate reflects diffusive relaxation of both
amplitude and phase
(see Sec.~\ref{sec:SMdecomp} of the
Supplemental Material~\cite{SM}).

Equation~\eqref{eq:lambdaI} identifies the spectral frequency
with the stationary average of the local phase transport
$\bm v\cdot\nabla\phi$, weighted by $R^2/M$.
We thus define the spectral-current field
\begin{equation}
 \bm h_Q=\frac{R^2}{M}\nabla\phi
 =\frac{\operatorname{Im}(Q^*\nabla Q)}{M}.
 \label{eq:hQ}
\end{equation}
The second expression remains well defined at zeros of
a smooth eigenfunction, where the phase is undefined.
For the associated Stratonovich current
$Y_Q(t)=\int_0^t\bm h_Q(\bm X_s)\circ d\bm X_s$,
the stationary mean rate $j_Q=\langle Y_Q(t)\rangle/t$
satisfies
\begin{equation}
 j_Q=\langle\bm h_Q\!\cdot\bm v\rangle_p=\lambda_I .
 \label{eq:jQ}
\end{equation}
Thus the spectral frequency is exactly the mean rate
of a trajectory current selected by the eigenfunction.

At short times, $\operatorname{Var}Y_Q(t)=2V_Qt+o(t)$,
where
\begin{equation}
 \begin{aligned}
 V_Q&=\epsilon\left\langle
 \bm h_Q^{\mathsf T}D\bm h_Q\right\rangle_p\\
 &=\frac{\epsilon}{M^2}\left\langle
 R^4(\nabla\phi)^{\mathsf T}D\nabla\phi\right\rangle_p .
 \end{aligned}
 \label{eq:VQ}
\end{equation}
Cauchy--Schwarz gives the stationary short-time current
uncertainty relation $j_Q^2\leq\sigma V_Q$
~\cite{DechantSasa2018,Manikandan2020,Otsubo2020}.
Together with Eq.~\eqref{eq:jQ}, this yields the
dissipation bound in Eq.~\eqref{eq:main}, with equality
if and only if $\bm v=kD\bm h_Q$ almost everywhere
with respect to $p$, for a spatially constant scalar
$k$~\cite{DechantSasa2021}.
Details are given in Sec.~\ref{sec:SMspectralcurrent}
of the Supplemental Material~\cite{SM}.

Note that $\lambda_R$ measures the decay of the oscillatory
mode, whereas $V_Q$ measures the short-time fluctuations
of the associated current.
Unlike $\lambda_R$, $V_Q$ contains no separate
amplitude-gradient term and weights the phase gradient
by $R^4$ rather than $R^2$.
There is no universal ordering between the two quantities.
For eigenfunctions with bounded amplitude, our bound
implies a uniformity-dependent dissipation--coherence
relation analogous to that derived by Gu for Markov
jump processes~\cite{Gu2026}
(see Sec.~I\,C of the Supplemental Material~\cite{SM}).
The spectral-current bound, however, does not require
the eigenmode amplitude to be bounded.

The spectral-current identity also yields a statistical
counterpart of the deterministic phase--tangent duality.
Defining the normalized spectral covector
$\bm{\mathcal Z}_Q=\bm h_Q/\lambda_I$, we obtain
\begin{equation}
 \langle\bm{\mathcal Z}_Q\!\cdot\bm v\rangle_p=1 .
 \label{eq:duality}
\end{equation}
Unlike the deterministic relation
$\bm\zeta\cdot\bm F=1$~\cite{NagayamaIto2025},
where $\bm\zeta$ is the phase-response covector
normalized by the angular frequency,
this duality holds as a stationary average rather
than pointwise.

Figure~\ref{fig:geometry} illustrates this geometry for
a noisy limit cycle and a stable focus.
The spectral covector $\bm{\mathcal Z}_Q$ is normal to
the eigenphase isochrons wherever it is nonzero,
whereas the probability velocity $\bm v$ need not be.
Their contraction measures the local amplitude-weighted
phase transport normalized by the spectral frequency.
The two fields determine the current weights underlying
our thermodynamic bounds:
$\bm h_Q=\lambda_I\bm{\mathcal Z}_Q$ for the
spectral-current bound in Eq.~\eqref{eq:main}, and
$\bm v$ itself for the speed bound in Eq.~\eqref{eq:speed}.

\textit{Probability-flow speed bound.—}
While the spectral current probes the transport of the
eigenphase, we now consider the speed of the stationary
probability flow itself.
To this end, we use $\bm v$ as the weight of a second
Stratonovich current,
$Y_v(t)=\int_0^t\bm v(\bm X_s)\circ d\bm X_s$,
whose mean rate is $\langle|\bm v|^2\rangle_p$ and
short-time variance coefficient is
$\epsilon\langle\bm v^{\mathsf T}D\bm v\rangle_p$.
Applying the current uncertainty relation gives
\begin{equation}
 \langle|\bm v|^2\rangle_p\leq\epsilon\sigma D_v,\qquad
 D_v=\frac{\langle\bm v^{\mathsf T}D\bm v\rangle_p}
 {\langle|\bm v|^2\rangle_p},
 \label{eq:DL}
\end{equation}
where $D_v$ is the diffusivity along the local flow
direction, averaged with weight $|\bm v|^2$ for a
nonzero stationary flow.
Using the Cauchy--Schwarz inequality
$\langle|\bm v|\rangle_p^2\leq
\langle|\bm v|^2\rangle_p$, we obtain
\begin{equation}
 j_L^2\leq\epsilon\sigma D_v,\qquad
 j_L=\langle|\bm v|\rangle_p .
 \label{eq:speed}
\end{equation}
In the weak-noise limit-cycle regime, the stationary
measure concentrates near the deterministic orbit,
and Eq.~\eqref{eq:speed} recovers the geometric
thermodynamic speed limit (TSL) of Nagayama and Ito
~\cite{NagayamaIto2025}.
At finite noise, however, the stationary flow need not
have a unique circulation period, so the product of
the mean flow speed and the spectral period need not
correspond to a well-defined cycle length.

Both bounds follow from the same stationary current
inequality.
For an admissible vector field $\bm h$, the associated
current has mean rate
$j_h=\langle\bm h\cdot\bm v\rangle_p$ and short-time
variance coefficient
$V_h=\epsilon\langle\bm h^{\mathsf T}D\bm h\rangle_p$.
To see how the tightness of the current inequality depends
on $\bm h$, we write
\begin{equation}
 \frac{j_h^2}{\sigma V_h}
 =
 \frac{\langle\bm h\cdot\bm v\rangle_p^2}
 {\langle\bm v^{\mathsf T}D^{-1}\bm v\rangle_p
  \langle\bm h^{\mathsf T}D\bm h\rangle_p}
 \equiv\cos^2\alpha_h,
 \label{eq:alignment}
\end{equation}
where $\alpha_h$ is the angle between
$D^{-1/2}\bm v$ and $D^{1/2}\bm h$ in the
Hilbert space weighted by the stationary density.
The tightness of the spectral-current bound is thus
given by $\cos^2\alpha_{h_Q}$, whereas that of the
mean-speed bound in Eq.~\eqref{eq:speed} is
$\cos^2\alpha_v
\langle|\bm v|\rangle_p^2/\langle|\bm v|^2\rangle_p$,
reflecting both geometric alignment and spatial
variations in the flow speed.

\textit{Examples.—}
We illustrate the two bounds with a noisy
Stuart--Landau (SL) oscillator and an analytically
tractable Ornstein--Uhlenbeck (OU) focus.
The SL oscillator allows us to study the crossover to the
weak-noise limit, while the OU focus provides an example
of saturation without a deterministic limit cycle.

\textit{Example A: Stuart--Landau oscillator.—}
We consider the noisy SL oscillator
~\cite{CaoTu2015,RemleinWeissmannSeifert2022,Kato2021},
\begin{equation}
 \dot z=(\mu+i\omega)z-(1+ic)|z|^2z+\sqrt{2\epsilon}\,\xi(t),
 \label{eq:SL}
\end{equation}
where $\mu>0$ is the linear growth rate, $\omega$ is
the linear angular frequency, $c$ controls nonisochronicity,
$z=x+iy=re^{i\theta}$, and $\xi=\xi_x+i\xi_y$,
with $\xi_x$ and $\xi_y$ independent unit white noises.
For $\Omega_0=\omega-c\mu\neq0$, the deterministic
limit cycle has radius $r_0=\sqrt\mu$ and angular
frequency $\Omega_0$.
The stationary density is rotationally symmetric,
with a purely angular probability velocity
\begin{equation}
 \bm v=r(\omega-cr^2)\bm e_\theta.
 \label{eq:SLv}
\end{equation}
The fundamental eigenmode $Q=q(r)e^{i\theta}$ has
radial amplitude and phase structure
(see Sec.~\ref{sec:SMSLeigenmode} of the
Supplemental Material~\cite{SM}).

\begin{figure}[t]
    \centering
    \includegraphics[width=\linewidth]{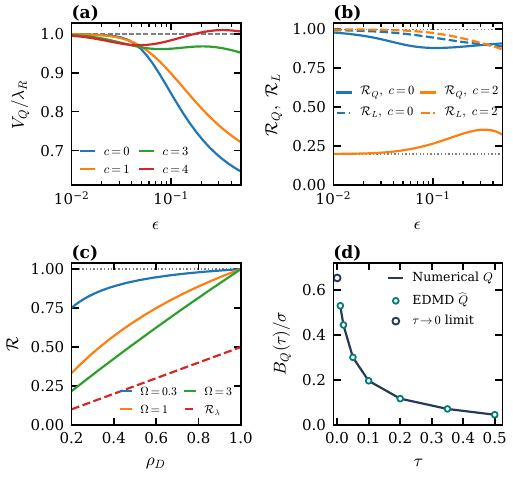}
    \caption{Thermodynamic bounds at finite noise and from
    sampled trajectories.
    (a) SL ratio $V_Q/\lambda_R$ versus $\epsilon$ for
    $c=0,1,3,4$.
    (b) SL bound efficiencies $\mathcal R_Q$ (solid) and
    $\mathcal R_L$ (dashed) versus $\epsilon$ for $c=0,2$.
    (c) OU ratios $\mathcal R_Q$ (solid) and
    $\mathcal R_\lambda$ (red dashed) versus diffusion
    isotropy $\rho_D$ for $\Omega=\omega/\gamma=0.3,1,3$.
    (d) SL finite-lag bound $B_Q(\tau)/\sigma$ for $c=1$
    and $\epsilon=0.2$, estimated using the numerical
    eigenmode $Q$ (solid line) and its approximation
    $\widehat Q$ obtained by extended dynamic mode
    decomposition (EDMD; green circles).
    Both estimates use the same independent trajectories.
    The dark open circle denotes the independently computed
    continuous-time limit $\lambda_I^2/(\sigma V_Q)$.
    All SL panels use $\mu=1$ and $\omega=5$.}
    \label{fig:bound}
\end{figure}

Figure~\ref{fig:bound}(a) shows that $V_Q/\lambda_R$
approaches unity at weak noise but can lie above or
below unity at finite noise.
Thus, $V_Q$ cannot generally be replaced by $\lambda_R$
in Eq.~\eqref{eq:main}.

Figure~\ref{fig:bound}(b) compares the spectral-current
bound efficiency $\mathcal R_Q=\lambda_I^2/(\sigma V_Q)$
with the mean-speed bound efficiency
$\mathcal R_L=j_L^2/(\epsilon\sigma D_v)$.
As $\epsilon\to0$, $\mathcal R_L\to1$ for both
$c=0$ and $c=2$, whereas $\mathcal R_Q$ approaches
$1$ and $1/5$, respectively.
The constant orbital speed accounts for the saturation
of the speed bound, while nonisochronicity tilts the
phase gradient away from the flow direction, reducing
$\mathcal R_Q$.
These weak-noise limits are derived below.

\textit{Example B: Ornstein--Uhlenbeck focus.—}
We consider a planar OU focus
~\cite{ThomasLindner2019,GodrecheLuck2019},
\begin{equation}
 \dot{\bm X}=
 \begin{pmatrix}
 -\gamma&-\omega\\
 \omega&-\gamma
 \end{pmatrix}\bm X
 +\sqrt{2\epsilon}\,G\bm\xi(t),
 \qquad
 D=GG^{\mathsf T}=\operatorname{diag}(1,\alpha),
 \label{eq:OU}
\end{equation}
where $\bm X=(x,y)^{\mathsf T}$, $\gamma>0$ is the
relaxation rate, $\omega\neq0$ is the signed angular
frequency, and $\alpha>0$ controls diffusion anisotropy.
Although deterministic trajectories spiral into a
stable fixed point, the oscillatory eigenmode $Q=x+iy$
has $\lambda_R=\gamma$ and $\lambda_I=\omega$,
independently of $\alpha$.

For isotropic diffusion ($\alpha=1$), the exact solution
gives $V_Q=\lambda_R/2$ and $\sigma V_Q=\lambda_I^2$.
The spectral-current bound saturates because
$\bm v=\omega M\bm h_Q$: the spectral current captures
both the direction and radial dependence of the flow.
The resulting equality $\sigma\lambda_R=2\lambda_I^2$
also saturates the OU dissipation--coherence bound
of Nagayama \textit{et al.}~\cite{NagayamaKolchinskyIto2026},
since the drift matrix is normal in diffusion-whitened
coordinates.
The full-velocity current saturates Eq.~\eqref{eq:DL},
but radial variations in speed yield $\mathcal R_L=\pi/4$
for the mean-speed bound
(see Sec.~\ref{sec:SMOUisotropic} of the
Supplemental Material~\cite{SM}).

For anisotropic diffusion ($\alpha\neq1$), we obtain
\begin{equation}
 \mathcal R_Q=\frac{\lambda_I^2}{\sigma V_Q}
 =\rho_D\frac{1+\Omega^2}{\rho_D+\Omega^2},
 \qquad
 \mathcal R_\lambda=
 \frac{\lambda_I^2}{\sigma\lambda_R}
 =\frac{\rho_D}{2},
 \label{eq:OUratios}
\end{equation}
where $\Omega=\omega/\gamma$ is the rotation-to-relaxation
ratio and $\rho_D=4\alpha/(1+\alpha)^2$ measures diffusion
isotropy ($0<\rho_D\leq1$, with equality at $\alpha=1$).
Both ratios are independent of $\epsilon$.
For fixed anisotropy, $\mathcal R_Q$ approaches unity
as $|\Omega|\to0$ and $\rho_D$ as $|\Omega|\to\infty$
[Fig.~\ref{fig:bound}(c)].
Moreover, $\mathcal R_Q\geq2\mathcal R_\lambda$,
so the spectral-current bound is at least as tight
as the OU dissipation--coherence bound
(see Sec.~\ref{sec:SMOUaniso} of the
Supplemental Material~\cite{SM}).

\textit{Inference from sampled trajectories.—}
We now consider how to estimate the spectral-current
bound from sampled trajectories.
Writing $Q=q_1+iq_2$, with $q_1=\operatorname{Re}Q$
and $q_2=\operatorname{Im}Q$, we have
$\bm h_Q=(q_1\nabla q_2-q_2\nabla q_1)/M$
from Eq.~\eqref{eq:hQ}.
Using the Stratonovich chain rule, we can write
the spectral current as
\[
 Y_Q(t)=\frac{1}{M}\int_0^t
 (q_1\circ dq_2-q_2\circ dq_1).
\]
Thus $Y_Q$ measures directed rotation in the complex
plane of $Q$, with mean rate $j_Q=\lambda_I$
[Eq.~\eqref{eq:jQ}].
For two observations separated by a time interval
$\tau$, integrating along the straight segment
joining the two mode values gives
\[
 A_\tau=\frac{q_1(t)q_2(t+\tau)-q_2(t)q_1(t+\tau)}{M},
\]
where $q_i(t)=q_i(\bm X_t)$.
This discrete spectral-current increment is antisymmetric
under exchange of the two observations.
Its mean gives the normalized cross-correlation
asymmetry, a signature of time-reversal breaking
~\cite{OhgaItoKolchinsky2023,Shiraishi2023}.

The eigenfunction equation gives the exact relation
$\langle A_\tau\rangle
=e^{-\lambda_R\tau}\sin(\lambda_I\tau)$,
so that $\langle A_\tau\rangle/\tau\to\lambda_I$
as $\tau\to0$.
At short lags, the leading contribution to $A_\tau$
is $\bm h_Q(\bm X_t)\cdot
(\bm X_{t+\tau}-\bm X_t)$, giving
$\langle A_\tau^2\rangle=2V_Q\tau+o(\tau)$
(see Sec.~\ref{sec:SMkoopman} of the
Supplemental Material~\cite{SM}).
We therefore define
\begin{equation}
 B_Q(\tau)\equiv
 \frac{2\langle A_\tau\rangle^2}
 {\tau\langle A_\tau^2\rangle},
 \qquad \tau>0.
 \label{eq:finite-lag-spectral-bound}
\end{equation}
For the observables $q_1$ and $q_2$, this ratio
coincides with the correlation-asymmetry estimator
of Raux \textit{et al.}~\cite{RauxMaierSeifert2026},
whose two-point inequality ensures
$B_Q(\tau)\leq\sigma$ at finite lag.
For the oscillatory eigenmode, the short-time moments
obtained above give
$B_Q(\tau)\to\lambda_I^2/V_Q$ as $\tau\to0^+$,
recovering the bound in Eq.~\eqref{eq:main}.

From sampled SL trajectories, we reconstruct an
approximation $\widehat Q$ to the oscillatory
eigenfunction using extended dynamic mode
decomposition (EDMD) with two-dimensional radial
basis functions
~\cite{Schmid2010,Williams2015,Klus2020,Takata2025}.
On independent trajectories, we estimate $B_Q(\tau)$
using both $\widehat Q$ and the reference eigenfunction
$Q$ computed from the backward generator.
The two estimates agree closely over the sampled
lags [Fig.~\ref{fig:bound}(d)].
At $\tau=0.01$, they yield
$B_{\widehat Q}(\tau)/\sigma=0.5293$ and
$B_Q(\tau)/\sigma=0.5274$, respectively.
The model-based $\sigma$ is used only for normalization;
the bound $B_{\widehat Q}$ is estimated entirely
from sampled states.
Details of the reconstruction and correlation-asymmetry
tests are given in Sec.~\ref{sec:SMkoopman} of the
Supplemental Material~\cite{SM}.

\textit{Weak-noise limit.—}
The two finite-noise bounds recover the established
limit-cycle relations in the weak-noise limit.
Consider a stable hyperbolic deterministic limit cycle
$\Gamma=\{\bm x_*(t):0\leq t<T\}$,
with period $T$ and angular frequency $\Omega=2\pi/T$.
Under a regular weak-noise limit of the fundamental
oscillatory branch, $\lambda_R\to0$, $\lambda_I\to\Omega$,
and the eigenfunction equation reduces to
$L_0Q_0=i\Omega Q_0$, where
$L_0=\bm F\cdot\nabla$ is the deterministic Koopman
generator.
The limiting eigenfunction can be normalized as
$Q_0=e^{i\Theta}$, with the deterministic asymptotic
phase $\Theta$ satisfying
\begin{equation}
 \bm F\cdot\nabla\Theta=\Omega.
 \label{eq:phase}
\end{equation}
Under the regularity conditions detailed in
Sec.~\ref{sec:weaknoise} of the Supplemental
Material~\cite{SM}, the eigenphase converges to
$\Theta$, and the spectral decay rate and current
variance coefficient agree to leading order:
\begin{equation}
 V_Q\sim\lambda_R\sim\epsilon
 \left\langle
 (\nabla\Theta)^{\mathsf T}D\nabla\Theta
 \right\rangle_\Gamma,
 \label{eq:weakV}
\end{equation}
where $\langle f\rangle_\Gamma
=T^{-1}\int_0^T f(\bm x_*(t))\,dt$.
Thus $V_Q/\lambda_R\to1$, and
Eq.~\eqref{eq:main} recovers the limit-cycle DCT,
$\sigma\lambda_R\gtrsim\lambda_I^2$
~\cite{SantolinFalasco2025,NagayamaIto2025}.
Moreover, the normalized spectral covector approaches
the deterministic phase-response covector,
$\bm{\mathcal Z}_Q\to
\bm\zeta=\nabla\Theta/\Omega$.
Equation~\eqref{eq:phase} then recovers the pointwise
duality $\bm\zeta\cdot\bm F=1$, the deterministic
counterpart of Eq.~\eqref{eq:duality}.

For the speed bound, the weak-noise convergence
of the stationary flow averages gives
$j_L\to\ell_{\rm LC}/T$ and
$\epsilon D_v/D_{\rm LC}\to1$.
Equation~\eqref{eq:speed} thus recovers, to leading
order, the geometric TSL of Nagayama and Ito
~\cite{NagayamaIto2025},
\begin{equation}
 \sigma T\gtrsim
 \frac{\ell_{\rm LC}^2}{T D_{\rm LC}},\qquad
 D_{\rm LC}=\epsilon
 \frac{\langle\bm F^{\mathsf T}D\bm F\rangle_\Gamma}
 {\langle|\bm F|^2\rangle_\Gamma},
 \label{eq:TSLweak}
\end{equation}
where $\ell_{\rm LC}$ is the orbit length and
$D_{\rm LC}$ is the tangential diffusion intensity
averaged with weight $|\bm F|^2$
(see Sec.~\ref{sec:SMweakspeed} of the
Supplemental Material~\cite{SM}).

For the SL oscillator with isotropic diffusion
and nonzero cycle frequency, the two efficiencies
approach
\begin{equation}
 \mathcal R_L\to1,\qquad
 \mathcal R_Q\to\frac{1}{1+c^2}.
 \label{eq:SLweaketa}
\end{equation}
The constant orbital speed ensures saturation
of the speed bound in this limit.
The phase gradient
$\nabla\Theta=(\bm e_\theta-c\bm e_r)/r$
forms an angle with the tangential flow whose
squared cosine is $1/(1+c^2)$, giving the
spectral-current efficiency through
Eq.~\eqref{eq:alignment}
(see Sec.~\ref{sec:SMSLweak} of the
Supplemental Material~\cite{SM}).

\textit{Discussion.—}
We have identified a trajectory current whose mean rate
equals the frequency of an oscillatory eigenmode.
Its short-time fluctuations determine a dissipation
bound at finite noise, showing that thermodynamic
constraints on oscillatory dynamics depend not only
on spectral eigenvalues but also on eigenfunction
geometry. The isotropic Ornstein--Uhlenbeck focus demonstrates
that this bound can saturate even without a
deterministic limit cycle. A complementary current weighted by the probability
velocity yields a bound on the mean flow speed.
Both bounds admit a common geometric interpretation
and recover the established dissipation--coherence
relation and geometric speed limit, respectively,
in the weak-noise limit.

Our Stuart--Landau example demonstrates that the
spectral-current bound can be estimated from sampled
trajectories without knowledge of the governing
equations. Once the oscillatory mode is reconstructed, the discrete
spectral-current increments can be calculated from its
values at pairs of times. This opens the possibility of inferring dissipation
from simultaneous recordings of rhythmic signals
in biochemical clocks and neural circuits.
Since experiments typically resolve only part of
the dynamics, important open questions are how
partial observation affects the inferred bound and
whether distinct oscillatory modes probe complementary
aspects of dissipation~\cite{Sekizawa2026}.

\textit{Acknowledgments.—}
The author acknowledges support from the Yunnan
Fundamental Research Projects (Grant No.~202401AU070216).
The author used ChatGPT (OpenAI) to assist with coding and checking mathematical derivations. All theoretical derivations, numerical results, and scientific conclusions were independently verified by the author, who takes full responsibility for the manuscript.
\bibliography{references}


\clearpage
\onecolumngrid
\setcounter{section}{0}
\setcounter{secnumdepth}{2}
\renewcommand{\thesection}{\Roman{section}}
\renewcommand{\thesubsection}{\Alph{subsection}}
\setcounter{equation}{0}
\renewcommand{\theequation}{S\arabic{equation}}
\setcounter{figure}{0}
\renewcommand{\thefigure}{S\arabic{figure}}
\setcounter{table}{0}
\renewcommand{\thetable}{S\arabic{table}}
\makeatletter
\renewcommand{\p@subsection}{\thesection.}
\@ifpackageloaded{hyperref}{%
  \renewcommand{\theHequation}{supp.\arabic{equation}}%
  \renewcommand{\theHfigure}{supp.\arabic{figure}}%
  \renewcommand{\theHtable}{supp.\arabic{table}}%
  \renewcommand{\theHsection}{supp.\arabic{section}}%
  \renewcommand{\theHsubsection}{\theHsection.\arabic{subsection}}%
}{}
\makeatother

\begin{center}
{\large\bfseries Supplemental Material for\\[2mm]
``Spectral-Current Bounds on Dissipation in Stochastic Oscillations''}
\end{center}

\vspace{0.5em}

\begin{center}
Chunming Zheng\\
\textit{School of Physics and Astronomy, Yunnan University,
Kunming 650091, China}
\end{center}

\vspace{0.5em}

\section{Stationary generator decomposition and spectral-current bound}

\subsection{Stationary generator and oscillatory spectrum}
\label{sec:SMdecomp}

We consider the diffusion process
\begin{equation}
 \dot{\bm X}
 =
 \bm F(\bm X)+\sqrt{2\epsilon}\,G\,\bm\xi(t),
 \qquad
 D=GG^{\mathsf T}>0,
 \label{eq:SMsde}
\end{equation}
where $\bm X\in\mathbb R^d$ denotes the state,
$\bm F$ is the deterministic drift, $\epsilon>0$ is the
noise strength, and $G$ is a constant noise-amplitude
matrix. The Gaussian white noises satisfy
$\langle\xi_i(t)\xi_j(t')\rangle
=\delta_{ij}\delta(t-t')$.
For the stationary density $p$, the probability current satisfies
\begin{equation}
 \bm J=\bm Fp-\epsilon D\nabla p,
 \qquad
 \nabla\cdot\bm J=0.
 \label{eq:SMcurrent}
\end{equation}
Applying It\^{o}'s formula to a smooth observable $f$, we obtain
the backward generator
\begin{equation}
 Lf=\bm F\cdot\nabla f
 +\epsilon\nabla\cdot(D\nabla f).
 \label{eq:SMgenerator}
\end{equation}
Introducing the probability velocity $\bm v=\bm J/p$,
we can decompose the generator as
~\cite{DaCostaPavliotis2023}
\begin{align}
 Lf
 &=
 \epsilon p^{-1}\nabla\cdot(pD\nabla f)
 +\bm v\cdot\nabla f
 \nonumber\\
 &\equiv L_s f+L_a f .
 \label{eq:SMdecomp}
\end{align}
Here $L_s$ and $L_a$ are the symmetric and antisymmetric
parts, respectively. Using integration by parts and
assuming vanishing boundary terms, we obtain
\begin{equation}
 \langle f,L_sg\rangle_p
 =
 -\epsilon
 \langle\nabla f,D\nabla g\rangle_p,
 \qquad
 L_s^\dagger=L_s ,
 \label{eq:SMselfadjoint}
\end{equation}
where $\langle f,g\rangle_p=\int p f^*g\,d\bm x$
is the stationary inner product, with $f^*$ denoting
the complex conjugate of $f$. Here $\dagger$ denotes
the adjoint with respect to this inner product.
Similarly, using $\nabla\cdot(p\bm v)=0$, we have
\begin{equation}
 \langle f,L_ag\rangle_p
 =
 -\langle L_af,g\rangle_p,
 \qquad
 L_a^\dagger=-L_a .
 \label{eq:SMantiadjoint}
\end{equation}
Thus $L_s$ describes reversible relaxation, while
$L_a$ describes transport along the stationary
probability flow. Equation~\eqref{eq:SMdecomp}
corresponds to Eq.~\eqref{eq:decomp} of the main text.

We now consider an oscillatory eigenmode,
\begin{equation}
 LQ=(-\lambda_R+i\lambda_I)Q,
 \qquad
 Q=Re^{i\phi},
 \qquad
 M=\langle R^2\rangle_p .
 \label{eq:SMeigen}
\end{equation}
Here $R=|Q|$ and $\phi=\arg Q$ are the amplitude and
phase of the eigenfunction, respectively, while
$\lambda_R>0$ and $\lambda_I$ are the decay rate and
signed angular frequency.
The following results hold for any admissible
complex eigenmode. To characterize stochastic
coherence and asymptotic phase, we consider the
slowest-decaying oscillatory branch.

Taking the stationary inner product of
Eq.~\eqref{eq:SMeigen} with $Q$, we obtain
\begin{equation}
 (-\lambda_R+i\lambda_I)M
 =
 \langle Q,L_sQ\rangle_p
 +
 \langle Q,L_aQ\rangle_p .
 \label{eq:SMeigenaverage}
\end{equation}
From Eq.~\eqref{eq:SMselfadjoint}, we see that
$\langle Q,L_sQ\rangle_p$ is real.
For the antisymmetric part, we have
\begin{align}
 Q^*L_aQ
 &=
 R\,\bm v\cdot\nabla R
 +iR^2\bm v\cdot\nabla\phi .
 \label{eq:SMantisymexpand}
\end{align}
Its real part vanishes upon stationary averaging:
\begin{equation}
 \left\langle R\,\bm v\cdot\nabla R\right\rangle_p
 =-\frac12\int R^2\nabla\cdot\bm J\,d\bm x=0 .
 \label{eq:SMrealvanish}
\end{equation}
Taking the imaginary part of
Eq.~\eqref{eq:SMeigenaverage}, we obtain
\begin{equation}
 \lambda_I
 =
 \frac{1}{M}
 \left\langle
 R^2\bm v\cdot\nabla\phi
 \right\rangle_p .
 \label{eq:SMlambdaI}
\end{equation}
To calculate the real part, we use
$\nabla Q=e^{i\phi}(\nabla R+iR\nabla\phi)$.
Since $D^{\mathsf T}=D$, we have
\[
 \langle\nabla Q,D\nabla Q\rangle_p
 =
 \left\langle
 (\nabla R)^{\mathsf T}D\nabla R
 +R^2(\nabla\phi)^{\mathsf T}D\nabla\phi
 \right\rangle_p .
\]
Using this expression in Eq.~\eqref{eq:SMselfadjoint}
and taking the real part of
Eq.~\eqref{eq:SMeigenaverage}, we obtain
\begin{equation}
 \lambda_R
 =
 \frac{\epsilon}{M}
 \left\langle
 (\nabla R)^{\mathsf T}D\nabla R
 +R^2(\nabla\phi)^{\mathsf T}D\nabla\phi
 \right\rangle_p .
 \label{eq:SMlambdaR}
\end{equation}
Note that both the amplitude and phase gradients
contribute to the decay rate.
Equations~\eqref{eq:SMlambdaI} and \eqref{eq:SMlambdaR}
give the frequency and decay rate in
Eqs.~\eqref{eq:lambdaI} and \eqref{eq:lambdaR}
of the main text.

\subsection{Spectral current and its fluctuations}
\label{sec:SMspectralcurrent}

From Eq.~\eqref{eq:SMlambdaI}, we define the
spectral-current field
\begin{equation}
 \bm h_Q
 =
 \frac{R^2}{M}\nabla\phi
 =
 \frac{\operatorname{Im}(Q^*\nabla Q)}{M}.
 \label{eq:SMhQ}
\end{equation}
Note that the second expression is well defined
even at zeros of $Q$, provided that $Q$ is
sufficiently smooth.
We consider the corresponding Stratonovich current
\begin{equation}
 Y_Q(t)
 =
 \int_0^t
 \bm h_Q(\bm X_s)\circ d\bm X_s .
 \label{eq:SMYQ}
\end{equation}
Converting the stochastic integral to It\^{o} form
and using integration by parts, we obtain
\[
 \frac{\langle Y_Q(t)\rangle}{t}
 =\left\langle\bm h_Q\cdot\bm F+
 \epsilon\sum_{i,j=1}^{d}D_{ij}\frac{\partial(h_Q)_j}{\partial x_i}\right\rangle_p
 =\int\bm h_Q\cdot\bm J\,d\bm x .
\]
Here $(h_Q)_j$ is the $j$th component of the
current weight $\bm h_Q$.
Using Eq.~\eqref{eq:SMlambdaI}, we have for every
$t>0$ in the stationary state
\begin{equation}
 j_Q=\frac{\langle Y_Q(t)\rangle}{t}
 =\langle\bm h_Q\cdot\bm v\rangle_p=\lambda_I .
 \label{eq:SMjQ}
\end{equation}
Equations~\eqref{eq:SMhQ} and \eqref{eq:SMjQ} give
the current weight and the spectral-current identity
in Eqs.~\eqref{eq:hQ} and \eqref{eq:jQ} of the
main text.

We next calculate the short-time variance of $Y_Q(t)$.
The quadratic variation of the martingale part is
$2\epsilon\int_0^t
(\bm h_Q^{\mathsf T}D\bm h_Q)(\bm X_s)\,ds$.
Since the drift terms contribute only at higher order
in $t$, we have in the stationary state
\begin{equation}
 \operatorname{Var}Y_Q(t)
 =
 2V_Qt+o(t),
 \qquad
 V_Q
 =
 \epsilon
 \left\langle
 \bm h_Q^{\mathsf T}D\bm h_Q
 \right\rangle_p .
 \label{eq:SMVQ}
\end{equation}
This gives the short-time variance coefficient in
Eq.~\eqref{eq:VQ} of the main text.
The stationary entropy-production rate is given by
\begin{equation}
 \sigma
 =
 \epsilon^{-1}
 \left\langle
 \bm v^{\mathsf T}D^{-1}\bm v
 \right\rangle_p .
 \label{eq:SMsigma}
\end{equation}

Using Eq.~\eqref{eq:SMjQ} and applying the
Cauchy--Schwarz inequality, we obtain
\begin{align}
 \lambda_I^2
 &=
 \left\langle
 (D^{-1/2}\bm v)\cdot
 (D^{1/2}\bm h_Q)
 \right\rangle_p^2
 \nonumber\\
 &\leq
 \left\langle
 \bm v^{\mathsf T}D^{-1}\bm v
 \right\rangle_p
 \left\langle
 \bm h_Q^{\mathsf T}D\bm h_Q
 \right\rangle_p
 \nonumber\\
 &=\sigma V_Q .
 \label{eq:SMbound}
\end{align}
We thus obtain the dissipation bound in
Eq.~\eqref{eq:main}. Equality holds if and only if
\begin{equation}
 \bm v=kD\bm h_Q
 \label{eq:SMequality}
\end{equation}
almost everywhere, where $k$ is a spatially
constant scalar.

For $\lambda_I\neq0$, we define the normalized
spectral covector
\begin{equation}
 \bm{\mathcal Z}_Q
 =
 \frac{\bm h_Q}{\lambda_I}
 \label{eq:SMZQ}
\end{equation}
and obtain from Eq.~\eqref{eq:SMjQ}
\begin{equation}
 \left\langle
 \bm{\mathcal Z}_Q\cdot\bm v
 \right\rangle_p=1 .
 \label{eq:SMduality}
\end{equation}
This is the statistical duality relation in
Eq.~\eqref{eq:duality} of the main text.

Substituting Eq.~\eqref{eq:SMhQ} into
Eq.~\eqref{eq:SMVQ}, we obtain
\begin{equation}
 V_Q
 =
 \frac{\epsilon}{M^2}
 \left\langle
 R^4(\nabla\phi)^{\mathsf T}
 D\nabla\phi
 \right\rangle_p .
\end{equation}
Comparing this expression with Eq.~\eqref{eq:SMlambdaR},
we see that $V_Q$ contains no separate amplitude-gradient
term and that the quadratic phase-gradient term is
weighted by $R^4$ instead of $R^2$.
In general, $V_Q$ and $\lambda_R$ are therefore
different at finite noise.

\subsection{Relation to eigenmode-uniformity bounds}
\label{sec:SMuniformity}

Here we compare our diffusion bound with the
mode-uniformity bound for Markov jump processes
derived by Gu~\cite{Gu2026}.
For an eigenmode with bounded amplitude, we define
the uniformity factor
\begin{equation}
 \eta_Q=
 \frac{\langle R^2\rangle_p}{R_{\max}^2},
 \qquad
 R_{\max}^2=\sup_{\bm x}R^2(\bm x),
 \qquad 0<\eta_Q\leq1 .
 \label{eq:SMetaGu}
\end{equation}
Since $R^4\leq R_{\max}^2R^2$,
Eqs.~\eqref{eq:SMVQ} and~\eqref{eq:SMlambdaR}
imply
\begin{align}
 V_Q
 &=\frac{\epsilon}{M^2}\left\langle
 R^4(\nabla\phi)^{\mathsf T}D\nabla\phi\right\rangle_p
 \nonumber\\
 &\leq\frac{\epsilon}{\eta_Q M}\left\langle
 R^2(\nabla\phi)^{\mathsf T}D\nabla\phi\right\rangle_p
 \leq\frac{\lambda_R}{\eta_Q}.
 \label{eq:SMVQGu}
\end{align}
Combining Eq.~\eqref{eq:SMVQGu} with
Eq.~\eqref{eq:SMbound}, we obtain
\begin{equation}
 \sigma\geq
 \frac{\lambda_I^2}{V_Q}
 \geq
 \eta_Q\frac{\lambda_I^2}{\lambda_R}.
 \label{eq:SMGuBound}
\end{equation}
We see that the spectral-current bound is at least
as tight as the uniformity-dependent bound.
For unbounded $R$, we set $\eta_Q=0$,
and the latter bound becomes trivial.
However, the spectral-current bound can still be
saturated, as we will show for the OU process below.

\section{Stuart--Landau oscillator}
\label{sec:SMSLmodel}

\subsection{Finite-noise properties and numerical eigenmode}
\label{sec:SMSLeigenmode}

We consider the noisy Stuart--Landau (SL) oscillator
\begin{equation}
 \dot z=(\mu+i\omega)z-(1+ic)|z|^2z
 +\sqrt{2\epsilon}\,\xi(t),\qquad z=x+iy=re^{i\theta},
 \label{eq:SMSL}
\end{equation}
where $\xi=\xi_x+i\xi_y$ has independent unit white-noise
components, so that $D=I$. Here $\mu>0$ is the linear
growth rate, $\omega$ is the linear frequency, and $c$
is the nonlinear frequency-shift coefficient.
The stationary density is rotationally symmetric.
The normalized radial density, including the polar
Jacobian, is given by
\begin{equation}
 \rho(r)\propto r\exp\!\left[
 \frac{\mu r^2/2-r^4/4}{\epsilon}\right].
 \label{eq:SMSLrho}
\end{equation}
The stationary probability velocity has only an angular
component,
\begin{equation}
 \bm v=r(\omega-cr^2)\bm e_\theta,
 \label{eq:SMSLv}
\end{equation}
with an angular velocity that depends on $r$.
Using Eq.~\eqref{eq:SMsigma}, we obtain the
entropy-production rate
\begin{equation}
 \sigma=\frac1\epsilon
 \left\langle r^2(\omega-cr^2)^2\right\rangle_\rho,
 \label{eq:SMSLsigma}
\end{equation}
where $\langle f\rangle_\rho=\int_0^\infty f(r)\rho(r)\,dr$.
Equation~\eqref{eq:SMSLv} corresponds to
Eq.~\eqref{eq:SLv} of the main text.

We write the winding-one eigenmode as $Q=q(r)e^{i\theta}$.
The radial backward eigenvalue equation is then given by
\begin{equation}
 \epsilon\left(q''+\frac{q'}r-\frac{q}{r^2}\right)
 +(\mu r-r^3)q'+i(\omega-cr^2)q
 =(-\lambda_R+i\lambda_I)q.
 \label{eq:SMSLradial}
\end{equation}
The amplitude and phase of the eigenfunction are
$R=|q|$ and $\phi=\theta+\arg q$, respectively.
The regularity condition at the origin requires
$q(r)\propto r$ near $r=0$.

To obtain the numerical results in Fig.~\ref{fig:bound}(a,b),
we introduce $s=r^2$ and write $q(r)=r u(s)$ to remove
the singular coefficients at the origin.
Substituting this expression into Eq.~\eqref{eq:SMSLradial},
we obtain the following operator acting on $u$:
\[
 4\epsilon s\,\partial_s^2+
 [8\epsilon+2s(\mu-s)]\partial_s+
 \mu-s+i(\omega-cs).
\]
We discretize this operator using centered finite differences
on a uniform $s$ grid with 1000 points for panel (a)
and 1200 points for panel (b).
We take
$r_{\max}=\max\{4,\sqrt{\mu+12\sqrt\epsilon+8\epsilon}\}$,
use the regular limiting equation at $s=0$, and impose
$\partial_su=0$ at the outer boundary, where the stationary
density is negligible.
We track the eigenvalue branch continuously as the
parameters are varied.
To check the numerical accuracy, we double the number
of grid points from 1000 to 2000.
The changes in $\lambda_R$ and $V_Q$ are less than
$0.06\%$ and $0.005\%$, respectively, at
$(c,\epsilon)=(0,0.01),(2,0.01),(1,0.2),(4,0.5)$.
Using the numerical eigenmode, we calculate
$V_Q/\lambda_R$ and $\mathcal R_Q$ shown in
Fig.~\ref{fig:bound}(a,b).

For the speed bound, we have $D_v=1$ and
$j_L=\langle r|\omega-cr^2|\rangle_\rho$.
The efficiency of the speed bound is thus given by
\begin{equation}
 \mathcal R_L=
 \frac{\langle r|\omega-cr^2|\rangle_\rho^2}
 {\langle r^2(\omega-cr^2)^2\rangle_\rho}\leq1.
 \label{eq:SMSLRL}
\end{equation}
Note that $\mathcal R_L$ can be calculated directly
from the stationary radial density.
The results are shown in Fig.~\ref{fig:bound}(b).

\subsection{Reconstruction of the oscillatory Koopman mode}
\label{sec:SMkoopman}

For a noisy SL oscillator, both the amplitude and phase
fluctuate along individual trajectories.
We seek a complex coordinate whose conditional mean
after a given time interval rotates by the same angle
and decays by the same factor, independently of the
initial state.
We reconstruct this coordinate using extended dynamic
mode decomposition (EDMD) from trajectories at
$(\mu,\omega,c,\epsilon)=(1,5,1,0.2)$.

We generate two independent ensembles, each consisting
of 64 trajectories of duration 200, with initial states
sampled from the stationary distribution.
Equation~\eqref{eq:SMSL} is integrated by symmetric
splitting of the deterministic flow and additive noise
with a time step of $0.0025$.
We record the state every $0.01$ time units.
For the mode reconstruction, we take every tenth
recorded state along each trajectory in the first
ensemble and pair consecutive states in the resulting
sequence.
We thus obtain 128\,000 pairs $(\bm x_m,\bm y_m)$,
where $\bm x_m$ and $\bm y_m$ are the states of the
same trajectory at times $t_m$ and $t_m+\tau_{\rm fit}$,
respectively, with $\tau_{\rm fit}=0.1$.
The second ensemble is used to calculate the correlation
functions and the dissipation bound.

Following Takata \textit{et al.}~\cite{Takata2025},
we express the coordinate as a linear combination
of radial basis functions in the $(x,y)$ plane.
We determine 128 centers using mini-batch $k$-means
on the sampled states $\bm x_m$.
The basis functions are given by
$\psi_j(\bm x)=d_j^2\log(d_j+\delta)$,
where $d_j$ is the distance from $\bm x$ to the
$j$th center and $\delta=10^{-4}$.
The small offset $\delta$ keeps the logarithm finite
at the center, where $\psi_j=0$.

Let $\bm\psi(\bm x)$ denote the row vector of the
basis functions evaluated at $\bm x$.
Each pair $(\bm x_m,\bm y_m)$ represents one
realization of the stochastic dynamics over the
time interval $\tau_{\rm fit}$.
We approximate the conditional mean of
$\bm\psi(\bm X_{t+\tau_{\rm fit}})$ given
$\bm X_t=\bm x$ by $\bm\psi(\bm x)K$.
The matrix $K$ thus represents the action of the
stochastic Koopman operator in the chosen basis.
We construct two matrices $\Psi_0$ and $\Psi_1$,
whose $m$th rows are $\bm\psi(\bm x_m)$ and
$\bm\psi(\bm y_m)$, respectively.
By fitting $\Psi_0 K$ to $\Psi_1$ using least squares
with a small regularization term, we obtain
\begin{equation}
 K=(\Psi_0^{\mathsf T}\Psi_0+10^{-3}I)^{-1}
   \Psi_0^{\mathsf T}\Psi_1 .
 \label{eq:SM-edmd}
\end{equation}
Here $I$ is the identity matrix.
Note that the regularization term $10^{-3}I$
is added to the unnormalized matrix
$\Psi_0^{\mathsf T}\Psi_0$.
This term stabilizes the fit when different linear
combinations of the basis functions take nearly
identical values on the sampled states.

To obtain the slowest-decaying oscillatory mode,
we select the eigenvalue $\kappa$ of $K$ with the
largest modulus among the positive-frequency modes.
Let $w$ be the corresponding right eigenvector.
The reconstructed eigenfunction is then given by
$\widehat Q(\bm x)=\bm\psi(\bm x)w$.
Over the time interval $\tau_{\rm fit}$, the amplitude
of the fitted conditional mean decreases by a factor
$|\kappa|$, while its phase increases by $\arg\kappa$.
The corresponding continuous-time eigenvalue is
$-\widehat\lambda_R+i\widehat\lambda_I
=\log(\kappa)/\tau_{\rm fit}\simeq-0.3747+3.7961i$.

For comparison, we calculate the reference eigenmode
used in Fig.~\ref{fig:bound}(d) by solving
Eq.~\eqref{eq:SMSLradial} on a uniform $r$ grid of
1200 intervals over $[0,3.5]$, with the boundary
conditions $q(0)=0$ and $q'(3.5)=0$.
The resulting eigenvalue is $-0.3773+3.8012i$.
Using 2400 intervals over $[0,4]$ instead, we find
that the changes in $\lambda_R$ and $V_Q$ are
both less than $0.0002\%$.

We next examine the correlation functions of the
reconstructed eigenmode using the second ensemble.
Writing $Q=q_1+iq_2$, with $q_1=\operatorname{Re}Q$
and $q_2=\operatorname{Im}Q$, we obtain from
Eq.~\eqref{eq:SMhQ}
\[
 \bm h_Q=\frac{q_1\nabla q_2-q_2\nabla q_1}{M}.
\]
Using the Stratonovich chain rule in Eq.~\eqref{eq:SMYQ},
we can write the spectral current as
\[
 Y_Q(t)=\frac{1}{M}\int_0^t
 (q_1\circ dq_2-q_2\circ dq_1).
\]
For two observations separated by a time interval $\tau$,
we consider the straight segment in the mode plane,
$q_i(u)=q_i(t)+u\Delta q_i$ for $0\leq u\leq1$,
where $q_i(t)=q_i(\bm X_t)$ and
$\Delta q_i=q_i(t+\tau)-q_i(t)$.
Integrating along this segment, we obtain
\begin{align*}
 A_\tau
 &=\frac{1}{M}\int_0^1
 \left[(q_1(t)+u\Delta q_1)\Delta q_2
 -(q_2(t)+u\Delta q_2)\Delta q_1\right]du\\
 &=\frac{q_1(t)q_2(t+\tau)-q_2(t)q_1(t+\tau)}{M}.
\end{align*}
Thus $A_\tau$ is the discrete spectral-current increment
defined in the main text.
At finite $\tau$, it need not equal the current increment
$Y_Q(t+\tau)-Y_Q(t)$ along the actual stochastic path.
Equivalently,
$A_\tau=\operatorname{Im}[Q(\bm X_t)^*Q(\bm X_{t+\tau})]/M$,
so its mean gives the normalized cross-correlation asymmetry.

For an exact eigenfunction $Q$, the conditional mean
of $Q(\bm X_{t+\tau})$ given $\bm X_t$ is
$(e^{\tau L}Q)(\bm X_t)$.
Multiplying by $Q(\bm X_t)^*$ and averaging over
the stationary density, we obtain
\[
 \langle Q(\bm X_t)^*Q(\bm X_{t+\tau})\rangle
 =\langle Q^*(e^{\tau L}Q)\rangle_p
 =M e^{(-\lambda_R+i\lambda_I)\tau}.
\]
Taking the imaginary part and dividing by $M$,
we obtain
$\langle A_\tau\rangle
=e^{-\lambda_R\tau}\sin(\lambda_I\tau)$.

To calculate the second moment of $A_\tau$ at small
$\tau$, we expand the mode value at time $t+\tau$.
Writing $\Delta\bm X=\bm X_{t+\tau}-\bm X_t$,
we have
\[
 A_\tau=\bm h_Q(\bm X_t)\cdot\Delta\bm X+\mathcal E_\tau,
 \qquad \langle|\mathcal E_\tau|^2\rangle=O(\tau^2).
\]
Using the noise covariance $2\epsilon D\tau$,
we obtain
\[
 \langle A_\tau^2\rangle
 =2\epsilon\tau\langle\bm h_Q^{\mathsf T}D\bm h_Q\rangle_p+o(\tau)
 =2V_Q\tau+o(\tau).
\]
Thus, for an exact eigenfunction with sufficiently smooth
components and the required finite moments, the initial slopes of
$\langle A_\tau\rangle$ and $\langle A_\tau^2\rangle$
are $\lambda_I$ and $2V_Q$, respectively.
These slopes agree with the continuous-time current
statistics in Eqs.~\eqref{eq:SMjQ} and \eqref{eq:SMVQ}.
Using these results in
Eq.~\eqref{eq:finite-lag-spectral-bound}, we obtain
$B_Q(\tau)\to\lambda_I^2/V_Q$ as $\tau\to0^+$.

\begin{figure}[t]
 \centering
 \includegraphics[width=0.55\linewidth]{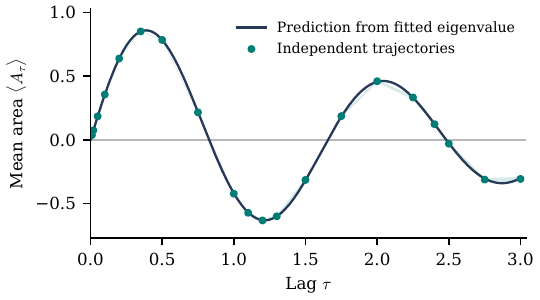}
 \caption{Cross-correlation asymmetry of the reconstructed mode
 used in Fig.~\ref{fig:bound}(d). The solid curve is the predicted
 normalized asymmetry
 $e^{-\widehat\lambda_R\tau}\sin(\widehat\lambda_I\tau)$
 obtained from the fitted Koopman eigenvalue. The circles are the
 mean areas evaluated on independent trajectories.}
 \label{fig:SM-koopman}
\end{figure}

In Fig.~\ref{fig:SM-koopman}, we compare the mean
signed area predicted from the fitted eigenvalue
with that calculated from the second ensemble,
keeping $\widehat Q$ fixed.
Note that the comparison is made also at lags
different from $\tau_{\rm fit}$, allowing us to
test whether the reconstructed mode describes
the same oscillation beyond the fitting interval.
To calculate the dissipation bound shown in
Fig.~\ref{fig:bound}(d), we use the two measured
moments of $A_\tau$ in
Eq.~\eqref{eq:finite-lag-spectral-bound}.
The two-point inequality of
Ref.~\cite{RauxMaierSeifert2026} holds for the
real and imaginary parts of $\widehat Q$ even
if $\widehat Q$ is only an approximate eigenfunction.
The measured ratio is subject to sampling fluctuations.
For the reference curve, we evaluate the radial
eigenfunction on the same trajectories.
Both bounds are normalized by $\sigma$ calculated
from the model.
The shaded bands represent pointwise 95\% bootstrap
intervals obtained by resampling whole trajectories
while keeping $\widehat Q$ fixed.

The weak-noise limits for this oscillator are derived in
Sec.~\ref{sec:SMSLweak}.


\section{Ornstein--Uhlenbeck focus}

To show that spectral oscillations and saturation of the
spectral-current bound do not require a deterministic
limit cycle, we consider the Ornstein--Uhlenbeck (OU) focus
\begin{equation}
 \dot{\bm X}=A\bm X+\sqrt{2\epsilon}\,G\bm\xi(t),
 \qquad
 A=\begin{pmatrix}
 -\gamma&-\omega\\
 \omega&-\gamma
 \end{pmatrix},
 \qquad
 D=GG^{\mathsf T}=\operatorname{diag}(1,\alpha),
 \label{eq:SMOU}
\end{equation}
where $\gamma>0$, $\omega\neq0$, and $\alpha>0$.
Equation~\eqref{eq:SMOU} corresponds to Eq.~\eqref{eq:OU}
of the main text, where we denote the drift matrix by $A$.
The origin is a stable focus of the deterministic dynamics.
The stationary covariance matrix $C$ satisfies the
Lyapunov equation
\begin{equation}
 AC+CA^{\mathsf T}+2\epsilon D=0.
 \label{eq:SMOULyapunov}
\end{equation}
For the eigenfunction $Q=x+iy$, the diffusion term
in the backward generator vanishes.
We thus have $LQ=(-\gamma+i\omega)Q$, giving
\begin{equation}
 \lambda_R=\gamma,\qquad \lambda_I=\omega.
 \label{eq:SMOUlambda}
\end{equation}
These are the eigenmode and the corresponding spectral
rates given in Example~B of the main text.

\subsection{Isotropic diffusion}
\label{sec:SMOUisotropic}

For $\alpha=1$, we obtain $C=(\epsilon/\gamma)I$
from Eq.~\eqref{eq:SMOULyapunov}.
The stationary density is a rotationally symmetric
Gaussian distribution,
\begin{equation}
 p(\bm x)=\frac{\gamma}{2\pi\epsilon}
 \exp\left(-\frac{\gamma r^2}{2\epsilon}\right),
 \label{eq:SMOUp}
\end{equation}
and the stationary probability velocity is given by
\begin{equation}
 \bm v=\omega r\bm e_\theta.
 \label{eq:SMOUv}
\end{equation}
Using $Q=re^{i\theta}$ and
$M=\langle r^2\rangle_p=2\epsilon/\gamma$
in Eq.~\eqref{eq:SMhQ}, we obtain
\begin{equation}
 \bm h_Q=\frac{r^2}{M}\nabla\theta
 =\frac{\gamma r}{2\epsilon}\bm e_\theta.
 \label{eq:SMOUhQ}
\end{equation}
Comparing Eqs.~\eqref{eq:SMOUv} and
\eqref{eq:SMOUhQ}, we see that $\bm v$ is proportional
to $D\bm h_Q$, and hence the spectral-current bound
is saturated.
From Eq.~\eqref{eq:SMVQ}, we obtain
\begin{equation}
 V_Q=\epsilon\langle|\bm h_Q|^2\rangle_p
 =\frac{\gamma}{2}=\frac{\lambda_R}{2}.
 \label{eq:SMOUVQ}
\end{equation}
The entropy-production rate is given by
$\sigma=\epsilon^{-1}\langle|\bm v|^2\rangle_p
=2\omega^2/\gamma$.
Combining this result with Eq.~\eqref{eq:SMOUVQ}
and using $\lambda_I=\omega$, we have
\begin{equation}
 \sigma V_Q=\lambda_I^2.
 \label{eq:SMOUsaturation}
\end{equation}
Equations~\eqref{eq:SMOUVQ} and \eqref{eq:SMOUsaturation}
give the saturation of Eq.~\eqref{eq:main} at
$V_Q=\lambda_R/2$ reported in Example~B of the main text.

The radial distribution is a Rayleigh distribution,
with $\langle r\rangle=\sqrt{\pi\epsilon/(2\gamma)}$
and $\langle r^2\rangle=2\epsilon/\gamma$.
Since $j_L=|\omega|\langle r\rangle$ and $D_v=1$,
the efficiency of the speed bound is given by
\begin{equation}
 \mathcal R_L=
 \frac{\langle r\rangle^2}{\langle r^2\rangle}
 =\frac{\pi}{4}.
 \label{eq:SMOURL}
\end{equation}
This is the speed-bound efficiency given in Example~B
of the main text.
Note that for $D=I$, Eq.~\eqref{eq:DL} becomes an
equality since $\epsilon\sigma=\langle|\bm v|^2\rangle_p$.
The factor $\pi/4$ arises from the difference between
the mean squared speed in Eq.~\eqref{eq:DL} and
the squared mean speed in Eq.~\eqref{eq:speed}.

Using $\bm{\mathcal Z}_Q=\bm h_Q/\lambda_I$ and
Eqs.~\eqref{eq:SMOUv} and \eqref{eq:SMOUhQ}, we obtain
\begin{equation}
 \bm{\mathcal Z}_Q\cdot\bm v
 =\frac{\gamma r^2}{2\epsilon},\qquad
 \langle\bm{\mathcal Z}_Q\cdot\bm v\rangle_p=1.
 \label{eq:SMOUduality}
\end{equation}
We see that $\bm{\mathcal Z}_Q\cdot\bm v$ depends
on $r$ even when the spectral-current bound is saturated.
Thus the duality relation in Eq.~\eqref{eq:duality}
of the main text holds on average rather than pointwise.

\subsection{Anisotropic diffusion}
\label{sec:SMOUaniso}

For $\alpha\neq1$, the rotation couples the fluctuations
along the two axes.
Solving Eq.~\eqref{eq:SMOULyapunov}, we obtain the
stationary covariance matrix
\begin{equation}
 C=\frac{\epsilon}{2\gamma(\gamma^2+\omega^2)}
 \begin{pmatrix}
 2\gamma^2+\omega^2(1+\alpha)
 &\gamma\omega(1-\alpha)\\
 \gamma\omega(1-\alpha)
 &2\gamma^2\alpha+\omega^2(1+\alpha)
 \end{pmatrix}.
 \label{eq:SMOUC}
\end{equation}
The spectral frequency and decay rate are still given
by Eq.~\eqref{eq:SMOUlambda}.
Using $M=\langle r^2\rangle_p$ and $Q=x+iy$,
we have
\begin{equation}
 M=\operatorname{tr}C
 =\frac{\epsilon(1+\alpha)}{\gamma},
 \qquad
 \bm h_Q=\frac{J\bm x}{M},
 \qquad
 J=\begin{pmatrix}0&-1\\1&0\end{pmatrix}.
 \label{eq:SMOUanisoM}
\end{equation}
Since $\nabla\ln p=-C^{-1}\bm x$, the stationary
probability velocity is given by
\begin{equation}
 \bm v=(A+\epsilon DC^{-1})\bm x
 =\frac{\omega M}{2}JC^{-1}\bm x.
 \label{eq:SMOUanisov}
\end{equation}
Substituting Eqs.~\eqref{eq:SMOUanisoM} and
\eqref{eq:SMOUanisov} into Eqs.~\eqref{eq:SMVQ}
and \eqref{eq:SMsigma}, respectively, we obtain
\begin{align}
 V_Q
 &=\frac{\epsilon}{M^2}
 \operatorname{tr}(J^{\mathsf T}DJ C),
 \nonumber\\
 \sigma
 &=\frac{1}{\epsilon}
 \operatorname{tr}\left[
 (A+\epsilon DC^{-1})^{\mathsf T}
 D^{-1}(A+\epsilon DC^{-1})C
 \right].
 \label{eq:SMOUanisoObs}
\end{align}
Here we introduce the ratio $\Omega=\omega/\gamma$
between the rotation and relaxation rates, and define
the diffusion-isotropy factor
\begin{equation}
 \rho_D=\frac{4\alpha}{(1+\alpha)^2},
 \qquad 0<\rho_D\leq1.
 \label{eq:SMOUrho}
\end{equation}
Substituting Eq.~\eqref{eq:SMOUC} into
Eq.~\eqref{eq:SMOUanisoObs}, we obtain
\begin{equation}
 V_Q=\frac{\gamma}{2}
 \frac{\Omega^2+\rho_D}{1+\Omega^2},
 \qquad
 \sigma=\frac{2\omega^2}{\gamma\rho_D}.
 \label{eq:SMOUanisoVals}
\end{equation}
Using $\lambda_I=\omega$ and $\lambda_R=\gamma$,
we calculate the efficiency of the spectral-current
bound and the corresponding ratio with $V_Q$ replaced
by $\lambda_R$,
\begin{equation}
 \mathcal R_Q=
 \frac{\lambda_I^2}{\sigma V_Q}
 =\rho_D\frac{1+\Omega^2}{\rho_D+\Omega^2},
 \qquad
 \mathcal R_\lambda=
 \frac{\lambda_I^2}{\sigma\lambda_R}
 =\frac{\rho_D}{2}.
 \label{eq:SMOUanisoRatios}
\end{equation}
These are the ratios in Eq.~\eqref{eq:OUratios}
of the main text, plotted in Fig.~\ref{fig:bound}(c).
For $\rho_D=1$, we recover $\mathcal R_Q=1$,
as obtained above for isotropic diffusion.
The other limiting cases and the independence of
these ratios from the noise strength are discussed
in Example~B of the main text.

\section{Weak-noise limit-cycle asymptotics}
\label{sec:weaknoise}

Near a stable limit cycle, amplitude perturbations relax,
while phase fluctuations accumulate.
Here we study the weak-noise limits of the two bounds
derived above.
Consider a stable hyperbolic limit cycle $\Gamma$,
traced by $\bm x_*(t)$ with period $T$ and angular
frequency $\Omega=2\pi/T$.
We keep $\bm F$ and the constant positive-definite
diffusion tensor $D$ fixed as $\epsilon\to0$,
with finite transverse relaxation rates.
We assume that the backward eigenmode admits a smooth
local expansion, including the derivatives needed below.
The stationary averages are dominated by fluctuations
near the cycle, and rare excursions are assumed not
to affect their leading-order behavior.

\subsection{Eigenmode perturbation and phase diffusion}

We consider the fundamental oscillatory mode satisfying
\begin{equation}
 (L_0+\epsilon L_1)Q_\epsilon=\Lambda_\epsilon Q_\epsilon,
 \quad L_0=\bm F\cdot\nabla,\quad
 L_1=\sum_{i,j=1}^{d}D_{ij}\partial_i\partial_j.
 \label{eq:SMweakeig}
\end{equation}
Here $L_0$ is the deterministic advection generator,
$L_1$ is the diffusion operator per unit noise strength,
$d$ is the dimension of the state space, and
$\partial_i=\partial/\partial x_i$.
Both the decay rate $\lambda_R$ and the frequency
$\lambda_I$ in $\Lambda_\epsilon=-\lambda_R+i\lambda_I$
depend on the noise strength.
For small $\epsilon$, we expand the eigenfunction
and the eigenvalue as
\begin{equation}
 Q_\epsilon=Q_0+\epsilon Q_1+o(\epsilon),\qquad
 \Lambda_\epsilon=\Lambda_0+\epsilon\Lambda_1+o(\epsilon).
 \label{eq:SMweakexpansion}
\end{equation}
Substituting these expansions into
Eq.~\eqref{eq:SMweakeig}, we obtain at leading order
$\bm F\cdot\nabla Q_0=\Lambda_0Q_0$.
For a mode with nonzero amplitude on the cycle,
the periodicity condition requires $e^{\Lambda_0T}=1$.
For the fundamental branch, we have $\Lambda_0=i\Omega$.
The deterministic asymptotic phase $\Theta$ satisfies
\begin{equation}
 \Theta(\bm x_*(t))=\Omega t\pmod{2\pi},\qquad
 \bm F\cdot\nabla\Theta=\Omega.
 \label{eq:SMdetphase}
\end{equation}
The second identity corresponds to
Eq.~\eqref{eq:phase} of the main text.
Choosing $Q_0(\bm x_*(0))=1$, we obtain
$Q_0=e^{i\Theta}$ on the cycle.
Since $Q_0e^{-i\Theta}$ is constant along deterministic
trajectories approaching the cycle, $Q_0=e^{i\Theta}$
also holds in the vicinity of the cycle.

At first order in $\epsilon$, we write
$Q_1=e^{i\Theta}u_1$ to separate the deterministic
phase dependence.
Substituting this expression into the eigenvalue
equation, we obtain
\begin{equation}
 \bm F\cdot\nabla u_1=\Lambda_1+d_\Theta-ik_\Theta,
 \quad d_\Theta=(\nabla\Theta)^{\mathsf T}D\nabla\Theta,
 \quad k_\Theta=\sum_{i,j=1}^{d}D_{ij}\partial_i\partial_j\Theta.
 \label{eq:SMu1}
\end{equation}
Since $u_1(\bm x_*(t))$ is $T$-periodic,
the time average of its derivative over one period
vanishes.
Averaging Eq.~\eqref{eq:SMu1} along the deterministic
cycle, we obtain
\begin{equation}
 \Lambda_1=-\mathcal D_\Theta+i\mathcal K_\Theta,\qquad
 \mathcal D_\Theta=\langle d_\Theta\rangle_\Gamma,\qquad
 \mathcal K_\Theta=\langle k_\Theta\rangle_\Gamma,
 \label{eq:SMphasecoefficients}
\end{equation}
where $\langle f\rangle_\Gamma=T^{-1}\int_0^T
f(\bm x_*(t))\,dt$ denotes the time average along
the deterministic cycle $\Gamma$.
Here $\mathcal D_\Theta$ is determined by the noise
projected onto the phase response and averaged over
one period, while $\mathcal K_\Theta$ gives the
frequency shift due to the curvature of the phase
function per unit noise strength.
The decay rate and frequency are thus given by
\begin{equation}
 \lambda_R=\epsilon\mathcal D_\Theta+o(\epsilon),\qquad
 \lambda_I=\Omega+\epsilon\mathcal K_\Theta+o(\epsilon).
 \label{eq:SMlambdaRweak}
\end{equation}
In deriving the weak-noise bounds below, we use
the leading-order coefficient $\mathcal D_\Theta$
of the decay rate and the limiting frequency
$\lambda_I\to\Omega$.

\subsection{Spectral-current fluctuations and phase response}

We write $Q_\epsilon=R_\epsilon e^{i\phi_\epsilon}$
and $M_\epsilon=\langle R_\epsilon^2\rangle_p$.
Here $p(\bm x)$ denotes the stationary density at
noise strength $\epsilon$, and
$\langle f\rangle_p=\int f(\bm x)p(\bm x)\,d\bm x$.
From the expansion about $Q_0=e^{i\Theta}$, we have
$R_\epsilon\to1$ and
$\nabla\phi_\epsilon\to\nabla\Theta$ near the cycle.
As $\epsilon\to0$, the stationary probability
concentrates on the cycle, with the probability
weight of each segment proportional to the time
spent there during one period.
We thus have $M_\epsilon\to1$.
The spectral-current weight
$\bm h_Q=(R_\epsilon^2/M_\epsilon)\nabla\phi_\epsilon$
then approaches the phase gradient near the cycle.
Using this result in
$V_Q=\epsilon\langle\bm h_Q^{\mathsf T}D\bm h_Q\rangle_p$,
we obtain
\begin{equation}
 V_Q=\epsilon\mathcal D_\Theta+o(\epsilon),\qquad
 V_Q/\lambda_R\to1.
 \label{eq:SMVQlambdaR}
\end{equation}
Comparing Eqs.~\eqref{eq:SMlambdaRweak} and
\eqref{eq:SMVQlambdaR}, we see that both the
short-time fluctuations of the spectral current
and the decay rate are determined by phase diffusion
to leading order in $\epsilon$.
This gives Eq.~\eqref{eq:weakV} of the main text.

Using $\bm{\mathcal Z}_Q=\bm h_Q/\lambda_I$
and $\lambda_I\to\Omega$, we obtain
\begin{equation}
 \bm h_Q\to\nabla\Theta,\qquad
 \bm{\mathcal Z}_Q\to
 \frac{\nabla\Theta}{\Omega}\equiv\bm\zeta,
 \qquad \bm\zeta_t\cdot\dot{\bm x}_*(t)=1,
 \label{eq:SMZweak}
\end{equation}
where $\bm\zeta_t=\bm\zeta(\bm x_*(t))$ is the
phase response along the cycle, normalized in
units of time.
The normalization condition follows from
$\bm F\cdot\nabla\Theta=\Omega$.
Taking the spatial gradient of this equation
and evaluating it along the deterministic
trajectory, we obtain the adjoint phase-response
equation
\begin{equation}
 \dot{\bm\zeta}_t=-A_t^{\mathsf T}\bm\zeta_t,\qquad
 A_t=\nabla\bm F(\bm x_*(t)),\qquad
 \bm\zeta_{t+T}=\bm\zeta_t.
 \label{eq:SMadjointphase}
\end{equation}
Here $A_t$ is the Jacobian of the drift evaluated
along the deterministic cycle, and $\mathsf T$
denotes matrix transpose.
With the normalization condition in
Eq.~\eqref{eq:SMZweak}, we recover the neutral
adjoint Floquet mode of
Refs.~\cite{SantolinFalasco2025,NagayamaIto2025}.
Note that the duality relation holds pointwise
on the deterministic cycle, whereas at finite
noise Eq.~\eqref{eq:duality} holds as a stationary
average.

\subsection{Stationary flow and the dissipation--coherence bound}

We next consider the weak-noise limit of the
stationary probability velocity and the
entropy-production rate.
At noise strength $\epsilon$, the probability
velocity is $\bm v_\epsilon=\bm J_\epsilon/p$,
where $\bm J_\epsilon$ is the stationary probability
current.
Using $\nabla\cdot\bm J_\epsilon=0$ and integrating
by parts with periodic boundary conditions or
sufficiently rapid decay at infinity, we obtain
\begin{equation}
 \left\langle
 \bm v_\epsilon\cdot\nabla\ln p
 \right\rangle_p=0.
 \label{eq:SMcurrentorthogonality}
\end{equation}
Substituting
$\bm F=\bm v_\epsilon+\epsilon D\nabla\ln p$
into $\langle\bm F^{\mathsf T}D^{-1}\bm F\rangle_p$
and using integration by parts,
$\langle\bm F\cdot\nabla\ln p\rangle_p
=-\langle\nabla\cdot\bm F\rangle_p$, we obtain
\begin{equation}
\begin{gathered}
 \epsilon\sigma_\epsilon
 =
 \left\langle
 \bm F^{\mathsf T}D^{-1}\bm F
 \right\rangle_p
 +\epsilon
 \left\langle\nabla\cdot\bm F\right\rangle_p,
 \\
 \left\langle
 (\bm v_\epsilon-\bm F)^{\mathsf T}D^{-1}
 (\bm v_\epsilon-\bm F)
 \right\rangle_p
 =
 -\epsilon
 \left\langle\nabla\cdot\bm F\right\rangle_p.
\end{gathered}
\label{eq:SMflowidentity}
\end{equation}
If $\langle\nabla\cdot\bm F\rangle_p$ remains bounded
as $\epsilon\to0$, we see from the second identity
that the mean squared difference between
$\bm v_\epsilon$ and $\bm F$ vanishes.
For the speed bound, we use
$D_v=\langle\bm v_\epsilon^{\mathsf T}D\bm v_\epsilon\rangle_p/
\langle|\bm v_\epsilon|^2\rangle_p$ as defined in the
main text.
Note that $D_v$ is the diffusion coefficient along
the flow direction averaged with a weight given by
the squared local speed.
Using Eq.~\eqref{eq:SMflowidentity} and the
concentration of the stationary probability on
the deterministic cycle, we obtain
\begin{align}
 \epsilon\sigma_\epsilon
 &\longrightarrow
 \left\langle
 \bm F^{\mathsf T}D^{-1}\bm F
 \right\rangle_\Gamma,
 \nonumber\\
 \left\langle|\bm v_\epsilon|\right\rangle_p
 &\longrightarrow\frac{\ell_{\rm LC}}{T},
 \qquad
 D_v\longrightarrow
 \frac{\langle\bm F^{\mathsf T}D\bm F\rangle_\Gamma}
 {\langle|\bm F|^2\rangle_\Gamma},
 \label{eq:SMflowweak}
\end{align}
where $\ell_{\rm LC}=\int_0^T|\bm F(\bm x_*(t))|\,dt$
is the length of the deterministic cycle.

Using Eqs.~\eqref{eq:SMlambdaRweak},
\eqref{eq:SMVQlambdaR}, and \eqref{eq:SMflowweak}
in the finite-noise bound
$\lambda_I^2\leq\sigma_\epsilon V_Q$, we obtain
\begin{equation}
 \lim_{\epsilon\to0}\frac{\lambda_I^2}{\sigma_\epsilon\lambda_R}
 =\frac{\Omega^2}{\langle\bm F^{\mathsf T}D^{-1}\bm F\rangle_\Gamma
 \,\mathcal D_\Theta}\leq1.
 \label{eq:SMweakDCT}
\end{equation}
In this limit, the leading-order dissipation is
determined by the deterministic motion along the
cycle, while the decay rate is determined by
phase diffusion.
Since $V_Q/\lambda_R\to1$, we recover the weak-noise
dissipation--coherence trade-off given in the main text.

To compare our result with the phase-response
description, we define the decay time
$\tau_c=\lambda_R^{-1}$, the entropy production
per period $\Sigma_T=\sigma_\epsilon T$, and
the number of coherent periods
$\mathcal N=\tau_c/T$.
Using these quantities in Eq.~\eqref{eq:SMweakDCT},
we obtain, at leading order in the weak-noise limit,
\begin{equation}
 4\pi^2\mathcal N\leq\Sigma_T,
 \label{eq:SMNagayamaDCT}
\end{equation}
which agrees with the result of
Ref.~\cite{NagayamaIto2025}.
Equivalently, we have
$2\pi\Omega\tau_c\leq\Sigma_T$,
as in Ref.~\cite{SantolinFalasco2025} at leading
weak-noise order.

Using $\nabla\Theta=\Omega\bm\zeta$ in
Eq.~\eqref{eq:SMphasecoefficients}, we can
express the phase-diffusion coefficient in terms
of the phase response as
\[
 \mathcal D_\Theta
 =
 \frac{\Omega^2}{T}
 \int_0^T
 \bm\zeta_t^{\mathsf T}D\bm\zeta_t\,dt.
\]
Substituting this expression into
Eq.~\eqref{eq:SMlambdaRweak}, we obtain the
correlation time to leading order in the
weak-noise limit,
\begin{equation}
 \tau_c
 =
 \frac{T^3}{
 4\pi^2\epsilon
 \displaystyle\int_0^T
 \bm\zeta_t^{\mathsf T}D\bm\zeta_t\,dt}
 .
 \label{eq:SMcorrelationmatch}
\end{equation}
This agrees with the phase-response expression
obtained in Refs.~\cite{NagayamaIto2025,SantolinFalasco2025}.
Note that $\tau_c$ here is the decay time of the
fundamental oscillatory mode.
The oscillatory component of the correlation
function of an observable has this decay rate
if the observable couples to this mode and the
mode dominates that component.

\subsection{Probability-flow speed bounds}
\label{sec:SMweakspeed}

In the weak-noise limit, the stationary flow follows
the deterministic cycle with tangent velocity
$\dot{\bm x}_*=\bm F(\bm x_*)$.
Following Nagayama and Ito~\cite{NagayamaIto2025},
we write the tangential diffusion intensity along
the cycle as
\[
 D_{\rm LC}=\epsilon\,
 \frac{\int_0^T\dot{\bm x}_*^{\mathsf T}D\dot{\bm x}_*\,dt}
      {\int_0^T|\dot{\bm x}_*|^2\,dt}.
\]
From Eq.~\eqref{eq:SMflowweak}, we have
$\epsilon D_v/D_{\rm LC}\to1$.
Multiplying the mean-square speed bound in
Eq.~\eqref{eq:DL} by $T^2$ and using
$\Sigma_T=\sigma_\epsilon T$, we obtain
to leading order in the weak-noise limit
\begin{equation}
 \ell_{\rm LC}^2
 \leq T\int_0^T|\bm F|^2\,dt
 \leq T D_{\rm LC}\Sigma_T .
 \label{eq:SMNagayamaTSL}
\end{equation}
The first inequality follows from the
Cauchy--Schwarz inequality, with equality
holding for constant orbital speed.
The second inequality follows from the
full-velocity current bound.
Combining these two inequalities, we recover
Eq.~\eqref{eq:TSLweak} of the main text and
the geometric speed limit of
Ref.~\cite{NagayamaIto2025} for the constant
diffusion tensor considered here.

\subsection{Application to the Stuart--Landau oscillator}
\label{sec:SMSLweak}

We now apply the above weak-noise results to
the SL oscillator in Eq.~\eqref{eq:SMSL},
with $\mu>0$ and fixed
$\Omega_0=\omega-c\mu\ne0$.
The radius of the deterministic cycle is
$r_0=\sqrt\mu$, and the asymptotic phase
satisfies
\begin{equation}
 \Theta=\theta-c\ln(r/r_0),\qquad
 \nabla\Theta=\frac{\bm e_\theta-c\bm e_r}{r},\qquad
 \Delta\Theta=0\quad(r>0).
 \label{eq:SMSLTheta}
\end{equation}
For isotropic diffusion ($D=I$), we have
$\Delta\Theta=0$ along the cycle, so the
first-order frequency correction in
Eq.~\eqref{eq:SMlambdaRweak} vanishes.
For the winding-one branch with signed frequency
$\Omega_0$, using Eqs.~\eqref{eq:SMlambdaRweak}
and \eqref{eq:SMVQlambdaR}, we obtain
\begin{equation}
 \lambda_R\sim V_Q\sim\frac{\epsilon(1+c^2)}\mu,
 \qquad \lambda_I=\Omega_0+o(\epsilon).
 \label{eq:SMSLweaklambda}
\end{equation}
Thus noise increases the decay rate without
changing the frequency to first order in
$\epsilon$.
The two terms in $1+c^2$ arise from direct
angular noise and the contribution of radial
fluctuations to phase diffusion, respectively.
Using $\bm v=r(\omega-cr^2)\bm e_\theta$,
we obtain $\epsilon\sigma\to\mu\Omega_0^2$.
Since $j_L\to\sqrt\mu\,|\Omega_0|$ and $D_v=1$,
the efficiencies of the two bounds satisfy
\begin{equation}
 \mathcal R_Q\to\frac1{1+c^2},\qquad \mathcal R_L\to1.
 \label{eq:SM_SL_ratios}
\end{equation}
These are the limits in Eq.~\eqref{eq:SLweaketa}
of the main text.
The speed bound is saturated because the speed
along the deterministic cycle is constant.
For $c\ne0$, radial fluctuations also contribute
to phase diffusion, resulting in a lower
efficiency of the spectral-current bound.

Note that the phase approximation is valid locally
near the cycle.
At finite noise, the average $\langle r^{-2}\rangle$
diverges at the origin and therefore cannot be
used in place of the orbital coefficient $1/\mu$.
However, the exact spectral-current weight remains
regular at the origin because
$Q_\epsilon\propto x+iy$ near the origin.
The case $\Omega_0=0$ is excluded here, since
the deterministic cycle becomes a circle of
equilibria.

\end{document}